\pdfoutput=1
\documentclass[cameraready]{Interspeech}

\title{MT-Sidon: Speaker-Activity-Guided \\Joint Target Speech Extraction and Restoration}

\author[affiliation={1,2}]{Wataru}{Nakata}
\author[affiliation={1,2}]{Yuki}{Saito}
\author[affiliation={1}]{Hiroshi}{Saruwatari}
\address{
    $^1$The University of Tokyo, Japan\\
    $^2$National Institute of Advanced Industrial Science and Technology (AIST), Japan
}

\email{nakata-wataru855@g.ecc.u-tokyo.ac.jp}


\usepackage{amsmath,amssymb}
\usepackage{graphicx}
\usepackage{booktabs}
\usepackage{multirow}
\usepackage{cite}
\usepackage{xcolor}
\usepackage{tikz}
\usetikzlibrary{positioning,arrows.meta,fit,calc}

\begin{document}

\maketitle

\begin{abstract}
Spoken dialogue models need clean per-speaker audio. Collecting such data from in-the-wild monaural audio is challenging.
This is because not only is the speech degraded, but the number of speakers is also often unknown. To acquire per-speaker clean audio from such recordings, we need a separation and restoration model that is robust to in-the-wild recordings with an unknown number of speakers.
To this end, we propose MT-Sidon. MT-Sidon extends the speech restoration model Sidon to speaker-activity-guided joint target speech extraction and restoration, with the speaker activity estimated by a diarization model. To achieve this, we use speaker kernels that condition the restoration model on the estimated activity to restore one speaker's track per forward pass. We evaluated MT-Sidon on tasks ranging from single-speaker restoration to speech extraction from multi-speaker conversations. The results show competitive performance on single-speaker restoration and improved performance on speech extraction from multi-speaker conversations.
\end{abstract}

\section{Introduction}
\label{sec:intro}

Spoken dialogue modeling~\cite{nguyen2023dgslm,defossez2024moshi}, which models human spoken conversations, and spoken dialogue generation~\cite{zhang2024covomix,zhu2025zipvoicedialog}, which synthesizes multi-speaker conversations from text, require large amounts of conversational speech.
Such data are especially useful as clean per-speaker tracks, which enable the analysis and modeling of conversational behaviors such as turn-taking, overlap, and backchannels.
To collect large amounts of speech, a common strategy is to use in-the-wild data from the Internet.
However, in-the-wild conversations are often recorded as a single monaural mixture with overlapping speakers and are degraded by noise, reverberation, and compression.
Using in-the-wild conversations therefore requires separating the speakers and recovering a clean track for each speaker.

One solution is to apply speech restoration~\cite{koizumi2023librittsr}, which recovers clean speech from degraded recordings, or speech separation~\cite{emilia}, which splits a mixture into per-speaker tracks.
One limitation of such methods for conversational speech is that existing restoration and separation approaches do not handle both in-the-wild degradations and varying speaker counts. %
Speech restoration models~\cite{liu2022voicefixer,serra2022universe,scheibler2024universepp,li2024masksr,reuse} such as Miipher~\cite{koizumi2023miipher,karita2025miipher2} and Sidon~\cite{nakata2025sidon} convert degraded recordings into clean speech.
Cascading restoration and separation is unreliable, because restoration can suppress overlap and separation degrades under noise~\cite{nakata2026dialoguesidon}. %
Unified speech restoration and separation models such as GENESES~\cite{asai2026geneses} and DialogueSidon~\cite{nakata2026dialoguesidon} instead extend restoration to two-speaker conversations and handle complex degradations, showing robustness on in-the-wild conversations~\cite{duplexchat}. %
However, these unified models assume two speakers in the mixture, which restricts their use to two-speaker conversations.
Other joint speech enhancement and separation methods~\cite{hu2023unifying,wang2024geco,saijo2023muse} include a model for a variable number of speakers~\cite{saijo2023muse}.
Yet they consider only noise, or noise and reverberation, and thus do not cover other in-the-wild degradations such as compression or packet loss. %

Another approach to acquiring per-speaker tracks from in-the-wild data is target speech extraction (TSE)~\cite{zmolikova2023tse}. TSE isolates one target speaker using an auxiliary clue, such as an enrollment utterance~\cite{xu2020spex}, or a video of the speaker's lip movement~\cite{afouras2018conversation}.
However, applying TSE to in-the-wild conversations faces three challenges. %
First, typical TSE models~\cite{xu2020spex} require an enrollment utterance, which is often unavailable for in-the-wild recordings. %
Second, TSE models trained on simulated mixtures degrade substantially on real conversations, whose noise, reverberation, and conversational dynamics are absent from simulated data~\cite{li2025realt,wang2026realtse}. %
Third, prior speaker-activity-driven TSE~\cite{delcroix2021sad} was trained with oracle activities on simulated mixtures, and diarizer-conditioned separation~\cite{boeddeker2024tssep} estimates time-frequency masks, which cannot restore a lost band or compressed speech. %

In this paper, we propose MT-Sidon, a model for speaker-activity-guided joint target speech extraction and restoration. 
Given a degraded monaural mixture and the speaker activity of a target and background speaker, it extracts the target speaker’s speech and restores it in a single forward pass.
The speaker activities are estimated framewise by a frozen diarizer, and running one forward pass per detected speaker yields a clean speaker track for each speaker. %
Because speaker activity alone specifies the target speaker, speech extraction itself requires no enrollment utterance.
We evaluate MT-Sidon across single-speaker speech restoration, two-speaker conversations, and speech extraction of one target speaker from two-to-eight-speaker mixtures on the REAL-T benchmark. %
Results show that MT-Sidon (i) is competitive with Sidon in single-speaker speech restoration, (ii) outperforms DialogueSidon in word error rate and predicted speech quality on two-speaker conversations, 
and (iii) lowers the token error rate below those of a joint multi-speaker baseline and other TSE methods on REAL-T.
The code\footnote{\url{https://github.com/sarulab-speech/Sidon}}, trained model\footnote{\url{https://hf.co/sarulab-speech/MT-Sidon}}, speech samples\footnote{\url{https://hf.co/spaces/sarulab-speech/MT-Sidon-samples}} and live demo\footnote{\url{https://hf.co/spaces/sarulab-speech/MT-Sidon-demo}} are available online.

\section{MT-Sidon}
\label{sec:method}

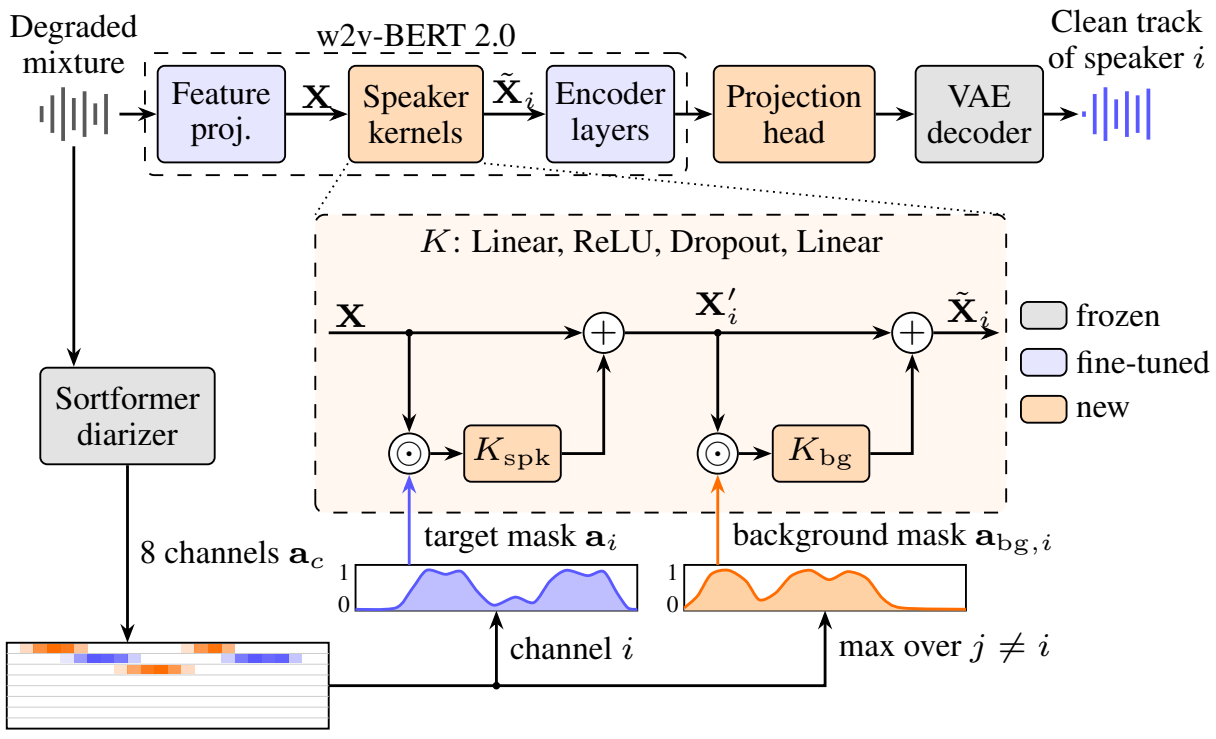
\begin{figure}[t]
  \centering
  \resizebox{\columnwidth}{!}{%
  \begin{tikzpicture}[
    font=\scriptsize,
    mod/.style={draw, rounded corners=1.5pt, align=center, inner sep=1.5pt, minimum width=2.25cm, minimum height=0.42cm},
    frozen/.style={mod, fill=gray!22},
    tuned/.style={mod, fill=blue!10},
    new/.style={mod, fill=orange!28},
    op/.style={draw, circle, fill=white, inner sep=0pt, minimum size=0.30cm},
    lab/.style={align=center, inner sep=1pt},
    arr/.style={-{Stealth[length=1.4mm]}, semithick},
    tgt/.style={fill=blue!65, draw=none},
    bg/.style={fill=orange!85!red, draw=none}
  ]
    \foreach \h [count=\k] in {.06,.14,.20,.12,.17,.08,.15}
      \draw[line width=0.8pt, black!65] (0.13+0.08*\k, 5.0-\h) -- (0.13+0.08*\k, 5.0+\h);
    \node[lab] at (0.45, 5.52) {Degraded\\mixture};
    \node[tuned,  minimum width=0.95cm, minimum height=0.72cm] (proj) at (1.55, 5.0) {Feature\\proj.};
    \node[new,    minimum width=1.00cm, minimum height=0.72cm] (sk)   at (3.00, 5.0) {Speaker\\kernels};
    \node[tuned,  minimum width=0.95cm, minimum height=0.72cm] (enc)  at (4.45, 5.0) {Encoder\\layers};
    \node[new,    minimum width=1.20cm, minimum height=0.72cm] (head) at (5.82, 5.0) {Projection\\head};
    \node[frozen, minimum width=0.95cm, minimum height=0.72cm] (dec)  at (7.20, 5.0) {VAE\\decoder};
    \foreach \h [count=\k] in {.02,.15,.20,.11,.17,.14,.19}
      \draw[line width=0.8pt, blue!65] (7.90+0.08*\k, 5.0-\h) -- (7.90+0.08*\k, 5.0+\h);
    \node[lab, anchor=south] at (8.30, 5.25) {Clean track\\of speaker $i$};
    \node[draw, dashed, rounded corners=2pt, inner sep=2.5pt, fit=(proj)(sk)(enc)] (w2v) {};
    \node[lab, anchor=south] at (w2v.north) {w2v-BERT 2.0};
    \draw[arr] (0.79, 5.0) -- (proj);
    \draw[arr] (proj) -- node[lab, above] {$\mathbf{X}$} (sk);
    \draw[arr] (sk) -- node[lab, above] {$\tilde{\mathbf{X}}_i$} (enc);
    \draw[arr] (enc) -- (head);
    \draw[arr] (head) -- (dec);
    \draw[arr] (dec) -- (7.94, 5.0);

    \node[frozen, minimum width=1.3cm, minimum height=0.72cm] (diar) at (0.85, 2.75) {Sortformer\\diarizer};
    \draw[arr] (0.45, 4.76) -- (diar.north -| 0.45,0);
    \draw[arr] (diar.south) -- (0.85, 1.06);
    \draw[arr] (2.35, 0.74) -| (6.05, 1.30);
    \draw[arr] (3.60, 0.74) -- (3.60, 1.30);
    \fill (3.60, 0.74) circle (0.8pt);
    \node[lab, anchor=west] at (3.66, 1.02) {channel $i$};
    \node[lab, anchor=west] at (6.11, 1.02) {max over $j \neq i$};
    \node[lab, anchor=west] at (0.90, 1.72) {8 channels $\mathbf{a}_c$};
    \node[lab, anchor=west] at (3.02, 1.84) {target mask $\mathbf{a}_i$};
    \node[lab, anchor=west] at (5.32, 1.84) {background mask $\mathbf{a}_{\mathrm{bg},i}$};
    \begin{scope}[shift={(-4.8,0)}]
    \draw[fill=white] (4.75, 0.42) rectangle (7.15, 1.06);
    \foreach \r in {1,...,7} \draw[black!20, line width=0.2pt] (4.75, 0.42+0.08*\r) -- (7.15, 0.42+0.08*\r);
    \foreach \x/\v in {4.85/.25, 4.95/.75, 5.05/1, 5.15/.9, 5.25/.4, 6.05/.2, 6.15/.7, 6.25/.95, 6.35/.5}
      \fill[bg, opacity=\v] (\x, 0.99) rectangle ++(0.10, 0.06);
    \foreach \x/\v in {5.15/.15, 5.25/.6, 5.35/1, 5.45/.95, 5.55/.8, 5.65/.3, 6.35/.3, 6.45/.8, 6.55/1, 6.65/.9, 6.75/.95, 6.85/.35}
      \fill[tgt, opacity=\v] (\x, 0.91) rectangle ++(0.10, 0.06);
    \foreach \x/\v in {5.55/.2, 5.65/.6, 5.75/.9, 5.85/1, 5.95/.7, 6.05/.25}
      \fill[bg, opacity=\v] (\x, 0.83) rectangle ++(0.10, 0.06);
    \end{scope}
    \begin{scope}[shift={(-1.0,-0.56)}]
    \draw[fill=white] (3.55, 1.86) rectangle (5.65, 2.20);
    \fill[blue!25] plot[smooth, tension=0.5] coordinates {(3.55,1.87) (3.85,1.88) (3.97,2.02) (4.08,2.16) (4.22,2.13) (4.34,2.15) (4.46,2.00) (4.58,1.90) (4.74,1.96) (4.88,1.92) (5.00,2.08) (5.12,2.16) (5.28,2.12) (5.40,2.15) (5.50,1.99) (5.58,1.88) (5.65,1.87)} -- (5.65,1.86) -- (3.55,1.86) -- cycle;
    \draw[blue!65, semithick] plot[smooth, tension=0.5] coordinates {(3.55,1.87) (3.85,1.88) (3.97,2.02) (4.08,2.16) (4.22,2.13) (4.34,2.15) (4.46,2.00) (4.58,1.90) (4.74,1.96) (4.88,1.92) (5.00,2.08) (5.12,2.16) (5.28,2.12) (5.40,2.15) (5.50,1.99) (5.58,1.88) (5.65,1.87)};
    \draw[fill=white] (6.00, 1.86) rectangle (8.10, 2.20);
    \fill[orange!35] plot[smooth, tension=0.5] coordinates {(6.00,1.88) (6.10,1.97) (6.20,2.13) (6.33,2.16) (6.46,2.08) (6.56,1.94) (6.68,1.99) (6.80,2.12) (6.94,2.16) (7.08,2.09) (7.22,2.15) (7.36,2.10) (7.48,1.95) (7.62,1.88) (8.10,1.87)} -- (8.10,1.86) -- (6.00,1.86) -- cycle;
    \draw[orange!85!red, semithick] plot[smooth, tension=0.5] coordinates {(6.00,1.88) (6.10,1.97) (6.20,2.13) (6.33,2.16) (6.46,2.08) (6.56,1.94) (6.68,1.99) (6.80,2.12) (6.94,2.16) (7.08,2.09) (7.22,2.15) (7.36,2.10) (7.48,1.95) (7.62,1.88) (8.10,1.87)};
    \foreach \x in {3.55, 6.00}
      {\node[anchor=east, inner sep=1pt, font=\tiny] at (\x, 2.15) {1}; \node[anchor=east, inner sep=1pt, font=\tiny] at (\x, 1.91) {0};}
    \end{scope}

    \begin{scope}[shift={(-1.1,-0.41)}]
    \draw[dashed, rounded corners=2pt, fill=orange!6] (3.35, 2.44) rectangle (8.50, 4.66);
    \draw[densely dotted] (sk.south west) -- (3.35, 4.66) (sk.south east) -- (8.50, 4.66);
    \node[lab] at (5.85, 4.44) {$K$: Linear, ReLU, Dropout, Linear};
    \node[op] (m1) at (4.05, 2.88) {$\odot$};
    \node[op] (m2) at (6.35, 2.88) {$\odot$};
    \node[new, minimum width=0.72cm] (k1) at (4.82, 2.88) {$K_{\mathrm{spk}}$};
    \node[new, minimum width=0.72cm] (k2) at (7.12, 2.88) {$K_{\mathrm{bg}}$};
    \node[op] (p1) at (5.50, 3.78) {$+$};
    \node[op] (p2) at (7.80, 3.78) {$+$};
    \draw[arr] (3.45, 3.78) node[above right, inner sep=1pt] {$\mathbf{X}$} -- (p1);
    \draw[arr] (p1) -- node[above, pos=0.35, inner sep=1.5pt] {$\mathbf{X}'_i$} (p2);
    \draw[arr] (p2) -- (8.45, 3.78) node[above left, inner sep=1pt] {$\tilde{\mathbf{X}}_i$};
    \fill (4.05, 3.78) circle (0.8pt) (6.35, 3.78) circle (0.8pt);
    \draw[arr] (4.05, 3.78) -- (m1);
    \draw[arr] (6.35, 3.78) -- (m2);
    \draw[arr] (m1) -- (k1);
    \draw[arr] (m2) -- (k2);
    \draw[arr] (k1) -| (p1);
    \draw[arr] (k2) -| (p2);
    \draw[arr, blue!65] (4.05, 2.05) -- (m1);
    \draw[arr, orange!85!red] (6.35, 2.05) -- (m2);

    \end{scope}

    \node[frozen, minimum width=0.34cm, minimum height=0.20cm] at (7.68, 3.50) {};
    \node[lab, anchor=west] at (7.88, 3.50) {frozen};
    \node[tuned, minimum width=0.34cm, minimum height=0.20cm] at (7.68, 3.15) {};
    \node[lab, anchor=west] at (7.88, 3.15) {fine-tuned};
    \node[new, minimum width=0.34cm, minimum height=0.20cm] at (7.68, 2.80) {};
    \node[lab, anchor=west] at (7.88, 2.80) {new};
  \end{tikzpicture}%
  }
  \vspace{-2mm}
  \caption{Overview of MT-Sidon. The speaker kernels inject the soft masks of speaker $i$ from the diarizer~\cite{medennikov2026nemotron} into w2v-BERT~2.0~\cite{barrault2023seamlessm4t}. The model runs once per detected speaker.}
  \label{fig:arch}
  \vspace{-2.5mm}
\end{figure}

MT-Sidon extends the speech restoration model Sidon~\cite{nakata2025sidon} to speaker-activity-guided joint target speech extraction and restoration, reconstructing a clean 24-kHz track per detected speaker from a degraded mixture. %
To extract one target speaker per forward pass, MT-Sidon incorporates speaker kernels~\cite{wang2025ssa} from multi-speaker speech recognition.
As shown in Figure~\ref{fig:arch}, MT-Sidon comprises (i) a frozen Sortformer diarizer estimating framewise speaker activities, (ii) a w2v-BERT~2.0 encoder conditioned via speaker kernels,
and (iii) a projection head paired with the frozen decoder of DialogueSidon’s SSL-VAE~\cite{nakata2026dialoguesidon}, a variational autoencoder (VAE) whose encoder compresses self-supervised learning (SSL) features into low-dimensional 50-Hz latents and whose decoder reconstructs 24-kHz waveforms directly from these latents. For each detected speaker $i$, the projection head, a per-frame multilayer perceptron (MLP), predicts the SSL-VAE latent $\hat{\mathbf{z}}_i(t) \in \mathbb{R}^D$ ($D = 32$) for each 20-ms frame $t \in \{1, \dots, T\}$, and the SSL-VAE decoder converts the predicted latents to a 24-kHz track. We fine-tune the pretrained w2v-BERT 2.0 feature projection and encoder layers jointly with the newly initialized speaker kernels and projection head using the mean squared error (MSE) loss
\begin{equation}
  \mathcal{L} = \frac{1}{TD} \sum_{t=1}^{T} \bigl\lVert \hat{\mathbf{z}}_i(t) - \mathbf{z}_i(t) \bigr\rVert_2^2,
  \label{eq:loss}
\end{equation}
where $\mathbf{z}_i(t)$ denotes the latent sampled from the frozen SSL-VAE encoder posterior for speaker $i$'s clean track. %

\subsection{Speaker activity conditioning using speaker kernels}
\label{sec:method_sk}
The speaker kernels tell the encoder when the target speaker and the other speakers are active, using speaker activities.
Given the mixture, the frozen Sortformer diarizer~\cite{park2025sortformer,medennikov2026nemotron} estimates framewise speaker activities $p_c(t) \in [0, 1]$ every 10~ms across its channels $c$. %
We average $p_c(t)$ over pairs of frames to the 20-ms encoder frame rate, obtaining the activity vector $\mathbf{a}_c = [a_c(1), \dots, a_c(T)]^\top \in [0, 1]^T$ where $T$ denote the total number of frames. %
For each detected target channel $i$, we use $\mathbf{a}_i$ as the target mask and the element-wise maximum over the remaining channels, $\mathbf{a}_{\mathrm{bg},i} = \max_{j \neq i} \mathbf{a}_j$, as the background mask. %
Following self-speaker adaptation~\cite{wang2025ssa}, we inject the target mask through a residual speaker kernel $K_{\mathrm{spk}}$ and, as in its public implementation\footnote{\url{https://github.com/NVIDIA-NeMo/Speech}}, then inject the background mask through a second one, $K_{\mathrm{bg}}$: %
\begin{equation}
  \mathbf{X}'_i = \mathbf{X} + K_{\mathrm{spk}}(\mathbf{X} \odot \mathbf{a}_i), \qquad
  \tilde{\mathbf{X}}_i = \mathbf{X}'_i + K_{\mathrm{bg}}(\mathbf{X}'_i \odot \mathbf{a}_{\mathrm{bg},i}),
  \label{eq:sk}
\end{equation}
where $\mathbf{X} \in \mathbb{R}^{T \times H}$ ($H = 1024$) denotes the projected input features of the first encoder layer, and $\odot$ denotes element-wise multiplication with the mask broadcast along $H$, scaling each frame's features by its mask value. %
Each speaker kernel transforms the resulting masked features while its residual connection preserves the original features.
The speaker kernels $K_{\mathrm{spk}}$ and $K_{\mathrm{bg}}$ have distinct weights that are reused across target speakers, and each applies $\mathrm{Linear}(H, H)$, $\mathrm{ReLU}$, $\mathrm{Dropout}(0.5)$, and $\mathrm{Linear}(H, H)$. %
Note that the masks only condition the encoder and do not constrain the output to follow them. %

\begin{table}[t]
  \centering
  \caption{Training datasets with the hours reported by DialogueSidon~\cite{nakata2026dialoguesidon}, Sidon~\cite{nakata2025sidon}, or the dataset cards. Each track of the conversation datasets were restored with Sidon.} %
  \label{tab:train_data}
  \scriptsize
  \setlength{\tabcolsep}{4pt}
  \begin{tabular}{llr}
    \toprule
    \textbf{Dataset} & \textbf{Languages} & \textbf{Hours} \\
    \midrule
    \multicolumn{3}{l}{\textit{Two-speaker conversation datasets}} \\
    Fisher~\cite{cieri2004fisher} & en & 1,958.5 \\ %
    Basis Conv.\ 1500~\cite{basis2026conversations} & 22 langs. & 1,502.0 \\ %
    OpenYap-1k~\cite{openyap2026} & en & 1,000 \\ %
    CallHome English~\cite{callhome2008eng} & en & 76.9 \\ %
    CallHome German~\cite{callhome2008deu} & de & 58.1 \\
    CallHome Japanese~\cite{callhome2008jpn} & ja & 49.3 \\
    CallHome Spanish~\cite{callhome2008spa} & es & 43.6 \\
    CallHome Mandarin~\cite{callhome2008zho} & zh & 39.5 \\
    \midrule
    \multicolumn{3}{l}{\textit{Single-speaker datasets}} \\
    FLEURS-R~\cite{ma2024fleursr} & 102 langs. & 1.3k \\ %
    LibriTTS-R~\cite{koizumi2023librittsr} & en & 585 \\ %
    EARS~\cite{richter2024ears} & en & 100 \\ %
    BibleTTS~\cite{meyer2022bibletts} & 5 African langs. & 80 \\ %
    VCTK~\cite{yamagishi2019vctk} & en & 44 \\ %
    Expresso~\cite{nguyen2023expresso} & en & 40 \\ %
    Hi-Fi-CAPTAIN~\cite{okamoto2023hificaptain} & en, ja & 36 \\ %
    JVS~\cite{takamichi2020jsutjvs} & ja & 24 \\ %
    JSUT~\cite{takamichi2020jsutjvs} & ja & 10 \\ %
    \bottomrule
  \end{tabular}
  \vspace{-2.5mm}
\end{table}

\subsection{Training with speaker activities and single-speaker union rule}
\label{sec:method_train}
We train MT-Sidon from pretrained w2v-BERT 2.0 model\footnote{\url{https://huggingface.co/facebook/w2v-bert-2.0}} on single-speaker data and conversation mixtures, which we create from two-speaker conversations by dynamic mixing~\cite{zeghidour2021wavesplit}. %
Conditioning training solely on binary reference voice activity detection (VAD) mismatches the speaker activities estimated by the diarizer at inference.
Following META-CAT~\cite{wang2025metacat}, we therefore use binary reference VAD on half of the training mixtures samples and frozen diarizer speaker activities $p_c(t)$ on the other half samples, matching channels to reference speakers by the Hungarian algorithm~\cite{kuhn1955hungarian}. %

In our preliminary experiments, adding single-speaker data to the training data caused severe errors in some extractions from multi-speaker conversations. We hypothesize that unmatched diarizer channels feeding $K_{\mathrm{bg}}$ cause these errors. %
When the diarizer splits one speaker across channels, unmatched channels route part of that speech to $K_{\mathrm{bg}}$ while the clean target track keeps it. The model can then learn to restore speech marked as background, including other speakers in a conversation. %
To prevent this behavior, we introduce a single-speaker union rule: on one-speaker training mixtures with diarizer speaker activities, we set the target mask to the union $\max_c a_c(t)$ across all channels and the background mask to zero. %
We apply this rule only in training. %

\begin{table*}[t]
  \centering
  \caption{Single-speaker speech restoration on LibriTTS and FLEURS. Best restored system per column in bold.} %
  \label{tab:single}
  \scriptsize
  \setlength{\tabcolsep}{3.8pt}
  \begin{tabular}{lrrrrrrrrr}
    \toprule
    & \multicolumn{3}{c}{\textbf{LibriTTS test-clean}} & \multicolumn{3}{c}{\textbf{LibriTTS test-other}} & \multicolumn{3}{c}{\textbf{FLEURS (100 langs.)}} \\
    \cmidrule(lr){2-4} \cmidrule(lr){5-7} \cmidrule(lr){8-10}
    \textbf{System} & WER[\%]$\downarrow$ & SIM$\uparrow$ & DNSMOS$\uparrow$
                    & WER[\%]$\downarrow$ & SIM$\uparrow$ & DNSMOS$\uparrow$
                    & CER[\%]$\downarrow$ & SIM$\uparrow$ & DNSMOS$\uparrow$ \\
    \midrule
    Input & 3.99 & 1.000 & 3.707 & 7.97 & 1.000 & 3.519 & 8.45 & 1.000 & 3.527 \\ %
    \midrule
    Miipher~\cite{koizumi2023miipher,koizumi2023librittsr,ma2024fleursr} & 4.67 & 0.942 & 3.707 & 9.00 & 0.930 & 3.568 & 9.43 & \textbf{0.979} & 3.955 \\ %
    Sidon~\cite{nakata2025sidon} & 4.19 & 0.974 & 3.861 & \textbf{8.70} & \textbf{0.964} & \textbf{3.780} & 8.91 & \textbf{0.979} & 3.936 \\ %
    MT-Sidon w/o per-speaker extraction & 4.29 & 0.972 & \textbf{3.862} & 9.35 & 0.960 & 3.747 & 9.07 & 0.977 & \textbf{3.979} \\ %
    \textbf{MT-Sidon (ours)} & \textbf{4.18} & \textbf{0.975} & 3.851 & 8.88 & 0.962 & 3.733 & \textbf{8.75} & \textbf{0.979} & 3.966 \\ %
    \bottomrule
  \end{tabular}
  \vspace{-2.5mm}
\end{table*}

\section{Experiments}
\label{sec:experiments}
We evaluated MT-Sidon on (i) single-speaker speech restoration, (ii) two-speaker conversations, and (iii) multi-speaker speech extraction.
\subsection{Experimental conditions}
\label{sec:exp_cond}

\noindent\textbf{Training data.}
Table~\ref{tab:train_data} lists our training datasets with the sizes in hours reported by their sources. Where a dataset specifies training, development, and test splits, we followed them, and otherwise we used all of its data for training. %
Single-speaker datasets provided 25\% of the training samples, and the rest were conversation mixtures of up to four speakers from the two-speaker conversation datasets. %
To make the model robust to in-the-wild degradations, we used complex simulation following prior work ~\cite{nakata2026dialoguesidon,saijo2025urgent,nakata2025sidon}.
Specifically, we degraded all inputs before mixing by applying each degradation independently to each speaker's track with probability 0.5: simulated room reverberation (0.1 to 1.0~s RT60), additive noise ($-5$ to 20~dB signal-to-noise ratio), band limitation, clipping, MP3 compression, and packet loss. 
For each conversation mixture, we drew the speaker count $n$ uniformly from one to four and took 30-second segments from different recordings, keeping only one random speaker of the last segment if $n$ was odd. %
To make the model robust to different loudness levels between speakers, we multiplied the degraded tracks of the two speakers of each segment by $r$ and $1-r$, with $r$ drawn from 0.3 to 0.7, and summed the kept speakers' tracks. %

\noindent\textbf{Model and training.}
As the diarizer, we used Nemotron-3-Diarization~\cite{medennikov2026nemotron}, a Sortformer-based~\cite{park2025sortformer} model with 99M parameters. %
For MT-Sidon, we fine-tuned all 24 w2v-BERT~2.0 encoder layers~\cite{barrault2023seamlessm4t}, and the total number of trainable parameters was 587M. %
MT-Sidon was trained for 100k steps on 32 H200 GPUs with AdamW~\cite{adamw} ($\beta_1 = 0.9$, $\beta_2 = 0.95$, weight decay 0.01) at a total batch size of 256, sampling one target speaker active for at least one second per mixture. %
The learning rate was $2 \times 10^{-5}$ for the encoder and $10^{-4}$ for the speaker kernels and projection head, with a 2k-step warmup and a linear decay to zero from 80k steps. %
We trained DialogueSidon's 32-dimensional, 50-Hz SSL-VAE~\cite{nakata2026dialoguesidon} on the single-speaker datasets with the same hyperparameters. %
As a baseline that predicts all speakers jointly, we trained MT-Sidon without per-speaker extraction.
Instead of predicting one speaker's SSL-VAE latents per forward pass, this model predicts the latents of four speakers in a single forward pass.
Its projection head therefore outputs $4D = 128$ dimensions per frame, one $D$-dimensional latent for each of four output slots, and an additional head predicts the probability that each slot holds a speaker. %
It matches MT-Sidon in data, encoder, SSL-VAE, MSE loss, and training steps, omitting the diarizer and speaker kernels. %

\subsection{Evaluation}
\label{sec:exp_eval}
\noindent\textbf{Common setup.}
Unless otherwise stated, MT-Sidon restored every detected channel (speaker activity above 0.5 for at least one second), keeping up to the four most active to match training. If none met this threshold, MT-Sidon restored the most active channel. %
In all evaluations, we compared MT-Sidon with the unprocessed input and MT-Sidon without per-speaker extraction, which restored every slot with existence probability above 0.5 unless otherwise stated. %

\noindent\textbf{Single-speaker restoration.}
Following Sidon, we used the test-clean and test-other subsets of LibriTTS~\cite{zen2019libritts} and the FLEURS~\cite{conneau2023fleurs} test sets of 100 languages. %
We also compared against Miipher~\cite{koizumi2023miipher} via LibriTTS-R~\cite{koizumi2023librittsr} and FLEURS-R~\cite{ma2024fleursr} and against Sidon~\cite{nakata2025sidon}. %

\begin{table*}[t]
  \centering
  \caption{Speech restoration on two-speaker conversations. OpenDialog has no per-speaker tracks or word times for SIM and F1, and its Noisy input is one track without a WER. Best restored system per column in bold.} %
  \label{tab:conv}
  \scriptsize
  \setlength{\tabcolsep}{3.8pt}
  \begin{tabular}{lcccccc}
    \toprule
    & \multicolumn{4}{c}{\textbf{Switchboard}} & \multicolumn{2}{c}{\textbf{OpenDialog}} \\
    \cmidrule(lr){2-5} \cmidrule(lr){6-7}
    \textbf{System} & WER[\%]$\downarrow$ & DNSMOS$\uparrow$ & SIM$\uparrow$ & VAD F1$\uparrow$
                    & WER[\%]$\downarrow$ & DNSMOS$\uparrow$ \\
    \midrule
    Noisy & 64.28 & 2.948 & 1.000 & 0.755 & --- & 3.813 \\ %
    \midrule
    DialogueSidon ($D=32$)~\cite{nakata2026dialoguesidon} & 32.01 & 3.345 & 0.887 & 0.915 & 32.91 & 3.346 \\
    MT-Sidon w/o per-speaker extraction & 34.85 & 3.361 & 0.884 & 0.875 & 35.15 & 3.325 \\ %
    \textbf{MT-Sidon (ours)} & \textbf{26.62} & \textbf{3.410} & \textbf{0.899} & \textbf{0.922} & \textbf{26.14} & \textbf{3.424} \\ %
    \bottomrule
  \end{tabular}
  \vspace{-2.5mm}
\end{table*}

\noindent\textbf{Two-speaker conversations.}
Following DialogueSidon, we used 100 conversations each from Switchboard~\cite{godfrey1992switchboard} and OpenDialog~\cite{zhu2025zipvoicedialog}.
We restored the two most active channels, or the two most likely slots without per-speaker extraction. %
We also compared against DialogueSidon as a whole system, which was trained on Fisher and CallHome only and uses the 13th w2v-BERT~2.0 layer with LoRA, its own SSL-VAE, a diffusion latent predictor, and no diarizer. %

\noindent\textbf{Speech extraction on REAL-T.}
We used the DEV, EVAL1, and EVAL2 evaluation sets of the REAL-T~\cite{li2025realt} TSE benchmark in English and Mandarin, and EVAL1 and EVAL2 combined (EVAL1+EVAL2) as in the corrected REAL-TSE Challenge ranking~\cite{wang2026realtse}, whose EVAL1 omits 70 samples. %
REAL-T specifies the target speaker by an enrollment utterance.
In MT-Sidon, we used enrollment anchoring to specify the target speaker. %
Specifically, we prepended the enrollment utterance of up to 20 seconds and 0.5 seconds of silence to the mixture at the diarizer input. %
The channel $i$ with the highest mean speaker activity over the enrollment then supplied $\mathbf{a}_i$ and $\mathbf{a}_{\mathrm{bg},i}$ over the mixture for the target speaker. %
If channel $i$ had under one second of speaker activity above 0.5 in the mixture, we instead extracted up to the four most active detected speakers and selected the track whose speaker embedding had the highest cosine similarity to that of the enrollment utterance, using the WavLM-SV~\cite{chen2022wavlm} speaker verification model. We call this WavLM-SV selection and also report MT-Sidon with it applied to all samples. %
MT-Sidon without per-speaker extraction always used WavLM-SV selection over its restored slots, because this model does not use speaker kernels. %
We also report published results of the challenge's top three offline systems, MERL~\cite{klement2026merl}, YiJiaHe~\cite{yijiahe2026}, and CARTSE~\cite{li2026cartse}. %
Note that MT-Sidon is not a challenge submission, and its diarizer was trained on the recordings of 1,104 of the 1,930 EVAL1 samples, which the challenge rules forbid. %

\noindent\textbf{Evaluation metrics.}
Speech restoration and speech extraction must preserve spoken content, speech timing, and speaker identity while improving sound quality, so we used the following metrics, computed for REAL-T by the REAL-TSE toolkit on tracks resampled to 16 kHz. %
For spoken content, we measured word error rate (WER) on LibriTTS and two-speaker conversations and character error rate (CER) on FLEURS with MMS-1b-all~\cite{pratap2024mms}, and token error rate (TER) on REAL-T with Zipformer~\cite{yao2024zipformer}. %
For speaker identity, we measured speaker similarity (SIM) as speaker-embedding cosine similarity between the output and the speaker's unprocessed recording with WavLM-SV (LibriTTS, FLEURS, Switchboard) or the enrollment with WeSpeaker~\cite{wang2023wespeaker} (REAL-T). %
For sound quality, we measured the overall quality with DNSMOS P.808 (DNSMOS)~\cite{reddy2021dnsmos} in all evaluations. %
For speech timing, we measured the F1 score of FireRedVAD~\cite{xu2026fireredasr2s}  against word (Switchboard) or utterance (REAL-T) times (VAD F1). %

\subsection{Results}
\label{sec:exp_results}
\begin{table}[t]
  \centering
  \caption{Results on REAL-T (---: not reported). Challenge systems' values are taken from their papers. $^\dagger$EVAL1 partially overlaps with the diarizer's training data. Best result per column in bold.} %
  \label{tab:realt}
  \scriptsize
  \setlength{\tabcolsep}{2.0pt}
  \begin{tabular}{lcccc}
    \toprule
    \textbf{System} & TER$\downarrow$ & DNSMOS$\uparrow$ & SIM$\uparrow$ & VAD F1$\uparrow$ \\
    \midrule
    \multicolumn{5}{l}{\textit{DEV}} \\
    Mixture & 0.759 & 2.721 & 0.506 & 0.840 \\ %
    MERL~\cite{klement2026merl} & 0.37 & --- & 0.55 & 0.88 \\ %
    CARTSE~\cite{li2026cartse} & 0.462 & --- & \textbf{0.614} & 0.895 \\ %
    MT-Sidon w/o per-speaker extraction & 0.470 & 3.544 & 0.353 & 0.837 \\ %
    MT-Sidon (WavLM-SV sel.) & 0.345 & 3.611 & 0.437 & 0.861 \\
    \textbf{MT-Sidon (enroll.\ anchor)} & \textbf{0.297} & \textbf{3.641} & 0.454 & \textbf{0.896} \\
    \midrule
    \multicolumn{5}{l}{\textit{EVAL1}$^\dagger$} \\
    Mixture & 0.806 & 2.775 & \textbf{0.535} & 0.833 \\ %
    MT-Sidon w/o per-speaker extraction & 0.477 & 3.587 & 0.387 & 0.805 \\
    MT-Sidon (WavLM-SV sel.) & 0.365 & 3.648 & 0.462 & 0.831 \\
    \textbf{MT-Sidon (enroll.\ anchor)} & \textbf{0.274} & \textbf{3.699} & 0.487 & \textbf{0.891} \\
    \midrule
    \multicolumn{5}{l}{\textit{EVAL2}} \\
    Mixture & 0.828 & 2.740 & \textbf{0.382} & \textbf{0.838} \\
    MT-Sidon w/o per-speaker extraction & 0.569 & 3.496 & 0.303 & 0.787 \\
    MT-Sidon (WavLM-SV sel.) & 0.451 & \textbf{3.594} & 0.366 & 0.797 \\
    \textbf{MT-Sidon (enroll.\ anchor)} & \textbf{0.416} & \textbf{3.594} & \textbf{0.382} & 0.824 \\
    \midrule
    \multicolumn{5}{l}{\textit{EVAL2, 5--8 speakers (937 samples)}} \\ %
    Mixture & 0.925 & 2.719 & \textbf{0.372} & \textbf{0.802} \\
    MT-Sidon w/o per-speaker extraction & 0.633 & 3.458 & 0.292 & 0.772 \\
    MT-Sidon (WavLM-SV sel.) & 0.502 & \textbf{3.549} & 0.356 & 0.760 \\
    \textbf{MT-Sidon (enroll.\ anchor)} & \textbf{0.476} & \textbf{3.549} & \textbf{0.372} & 0.786 \\
    \midrule
    \multicolumn{5}{l}{\textit{EVAL1+EVAL2 (corrected challenge ranking)}$^\dagger$} \\
    Mixture & 0.819 & 2.754 & 0.442 & 0.836 \\ %
    MERL~\cite{klement2026merl} & 0.462 & 3.373 & 0.537 & 0.864 \\ %
    YiJiaHe~\cite{yijiahe2026} & 0.509 & 3.128 & \textbf{0.564} & \textbf{0.872} \\
    CARTSE~\cite{li2026cartse} & 0.525 & 3.139 & 0.544 & 0.858 \\
    MT-Sidon w/o per-speaker extraction & 0.533 & 3.531 & 0.336 & 0.794 \\
    MT-Sidon (WavLM-SV sel.) & 0.418 & 3.615 & 0.403 & 0.810 \\ %
    \textbf{MT-Sidon (enroll.\ anchor)} & \textbf{0.361} & \textbf{3.635} & 0.423 & 0.850 \\
    \bottomrule
  \end{tabular}
  \vspace{-2.5mm}
\end{table}

\noindent\textbf{Single-speaker restoration.}
Table~\ref{tab:single} shows the results of the single-speaker speech restoration evaluation.
Although MT-Sidon was not trained solely for single-speaker restoration, its restoration performance was competitive with that of Sidon, a model trained specifically for that purpose.
Specifically, MT-Sidon had a lower CER on FLEURS and a WER within 0.01 points of Sidon's on LibriTTS test-clean, whereas its WER on test-other was 0.18 points higher. %
It can also be seen that MT-Sidon without per-speaker extraction had higher WER and CER and lower SIM than MT-Sidon on all three test sets.
This result indicates that conditioning the model on per-speaker activity, rather than predicting four slots jointly, helps preserve spoken content and speaker identity even on single-speaker inputs.

\noindent\textbf{Two-speaker conversations.}
Table~\ref{tab:conv} shows the evaluation results on two-speaker conversations. MT-Sidon outperforms DialogueSidon and MT-Sidon without per-speaker extraction in all metrics. %
The gains over MT-Sidon without per-speaker extraction suggest that speaker-activity conditioning helps even on two-speaker conversations. %

\begin{table}[t]
  \centering
  \caption{Ablation results in WER (\%), or CER (\%) on FLEURS. Best value per column in bold.} %
  \label{tab:ablation}
  \scriptsize
  \setlength{\tabcolsep}{3.8pt}
  \begin{tabular}{lccc}
    \toprule
    \textbf{Variant} & Switchboard & OpenDialog & FLEURS \\
    \midrule
    Conversations only & 26.82 & 26.79 & 9.08 \\ %
    \quad + single-speaker data & 28.10 & 30.02 & \textbf{8.73} \\
    \quad + union rule (\textbf{MT-Sidon}) & \textbf{26.62} & \textbf{26.14} & 8.75 \\
    \bottomrule
  \end{tabular}
  \vspace{-2.5mm}
\end{table}

\noindent\textbf{Speech extraction on REAL-T.}
Table~\ref{tab:realt} reports speech extraction results on REAL-T. 
MT-Sidon was particularly strong in TER and DNSMOS compared with the other systems.
We can also see that enrollment anchoring was effective in all metrics compared with WavLM-SV selection.
Notably, on the EVAL2 samples with five to eight speakers, even though this number of speakers was not included in the training data of MT-Sidon, MT-Sidon still lowered TER compared to the original mixture.
However, MT-Sidon has lower SIM than the challenge systems and the unprocessed mixture on DEV and EVAL1+EVAL2, and lower EVAL1+EVAL2 F1 than the challenge systems. %
There are two possible reasons for this performance degradation in these metrics.
First, MT-Sidon uses the enrollment utterance only to obtain the speaker activity, so it has less speaker information than the challenge systems.
Second, this type of generative speech restoration framework is known to fall behind in speaker similarity, as reported in previous work~\cite{saijo2025urgent}.
Room for improvement remains in this direction.

\noindent\textbf{Ablation study.}
Table~\ref{tab:ablation} shows the results of the ablation study on single-speaker data and the single-speaker union rule.
Training on conversation mixtures alone gives a worse FLEURS CER than Sidon. %
Adding single-speaker data improves the FLEURS CER, but the WER on Switchboard and OpenDialog worsens. Finally, with the single-speaker union rule, the WER on Switchboard and OpenDialog improves while a low CER on FLEURS is maintained.
These results confirm that single-speaker data are necessary for strong single-speaker restoration and that the single-speaker union rule keeps them from harming multi-speaker extraction.

\section{Conclusion}
\label{sec:conclusion}

We presented MT-Sidon, a model for speaker-activity-guided joint target speech extraction and restoration.
It extends the single-speaker speech restoration model Sidon to joint extraction and restoration for single-speaker recordings and multi-speaker conversations.
The core idea is to bring speaker kernels, originally proposed for multi-speaker speech recognition, into this task.
Evaluation results confirm that it is effective on two-speaker and multi-speaker conversations while maintaining its performance on single-speaker restoration.
In future work, we will extend this idea further to improve speaker similarity.

\section{Generative AI Use Disclosure}
LLM agents (Claude Opus 5.5, GPT-astra-6.2, Gemini Neon) were used in the implementation and refining the content of paper.
\section{Acknowledgements}
This work was supported by JST Moonshot JPMJMS2011, JST BOOST JPMJBY24C9, JSPS KAKENHI, Grant Number 25KJ0806, and the AIST policy-based budget project ``R\&D on Generative AI Foundation Models for the Physical Domain''
\bibliographystyle{IEEEtran}
\bibliography{refs}

\begin{thebibliography}{10}
\providecommand{\url}[1]{#1}
\csname url@samestyle\endcsname
\providecommand{\newblock}{\relax}
\providecommand{\bibinfo}[2]{#2}
\providecommand{\BIBentrySTDinterwordspacing}{\spaceskip=0pt\relax}
\providecommand{\BIBentryALTinterwordstretchfactor}{4}
\providecommand{\BIBentryALTinterwordspacing}{\spaceskip=\fontdimen2\font plus
\BIBentryALTinterwordstretchfactor\fontdimen3\font minus
  \fontdimen4\font\relax}
\providecommand{\BIBforeignlanguage}[2]{{%
\expandafter\ifx\csname l@#1\endcsname\relax
\typeout{** WARNING: IEEEtran.bst: No hyphenation pattern has been}%
\typeout{** loaded for the language `#1'. Using the pattern for}%
\typeout{** the default language instead.}%
\else
\language=\csname l@#1\endcsname
\fi
#2}}
\providecommand{\BIBdecl}{\relax}
\BIBdecl

\bibitem{nguyen2023dgslm}
T.~A. Nguyen, E.~Kharitonov, J.~Copet, Y.~Adi, W.-N. Hsu, A.~Elkahky,
  P.~Tomasello, R.~Algayres, B.~Sagot, A.~Mohamed, and E.~Dupoux, ``Generative
  spoken dialogue language modeling,'' \emph{Transactions of the Association
  for Computational Linguistics}, vol.~11, pp. 250--266, 2023.

\bibitem{defossez2024moshi}
A.~D{\'e}fossez, L.~Mazar{\'e}, M.~Orsini, A.~Royer, P.~P{\'e}rez,
  H.~J{\'e}gou, E.~Grave, and N.~Zeghidour, ``Moshi: A speech-text foundation
  model for real-time dialogue,'' \emph{arXiv preprint arXiv:2410.00037}, 2024.

\bibitem{zhang2024covomix}
L.~Zhang, Y.~Qian, L.~Zhou, S.~Liu, D.~Wang, X.~Wang, M.~Yousefi, Y.~Qian,
  J.~Li, L.~He, S.~Zhao, and M.~Zeng, ``{CoVoMix}: Advancing zero-shot speech
  generation for human-like multi-talker conversations,'' in \emph{Proc.
  NeurIPS}, vol.~37, 2024, pp. 100\,291--100\,317.

\bibitem{zhu2025zipvoicedialog}
H.~Zhu, W.~Kang, L.~Guo, Z.~Yao, F.~Kuang, W.~Zhuang, Z.~Li, Z.~Han, D.~Zhang,
  X.~Zhang, X.~Song, L.~Ye, L.~Lin, and D.~Povey, ``{ZipVoice-Dialog}:
  Non-autoregressive spoken dialogue generation with flow matching,'' in
  \emph{Findings of ACL}, 2026, pp. 38\,717--38\,729.

\bibitem{koizumi2023librittsr}
Y.~Koizumi, H.~Zen, S.~Karita, Y.~Ding, K.~Yatabe, N.~Morioka, M.~Bacchiani,
  Y.~Zhang, W.~Han, and A.~Bapna, ``{LibriTTS-R}: A restored multi-speaker
  text-to-speech corpus,'' in \emph{Proc. Interspeech}, 2023, pp. 5496--5500.

\bibitem{emilia}
H.~He, Z.~Shang, C.~Wang, X.~Li, Y.~Gu, H.~Hua, L.~Liu, C.~Yang, J.~Li, P.~Shi,
  Y.~Wang, K.~Chen, P.~Zhang, and Z.~Wu, ``{Emilia}: An extensive,
  multilingual, and diverse speech dataset for large-scale speech generation,''
  in \emph{Proc. IEEE SLT}, 2024, pp. 885--890.

\bibitem{liu2022voicefixer}
H.~Liu, X.~Liu, Q.~Kong, Q.~Tian, Y.~Zhao, D.~Wang, C.~Huang, and Y.~Wang,
  ``{VoiceFixer}: A unified framework for high-fidelity speech restoration,''
  in \emph{Proc. Interspeech}, 2022, pp. 4232--4236.

\bibitem{serra2022universe}
J.~Serr{\`a}, S.~Pascual, J.~Pons, R.~O. Araz, and D.~Scaini, ``Universal
  speech enhancement with score-based diffusion,'' 2022.

\bibitem{scheibler2024universepp}
R.~Scheibler, Y.~Fujita, Y.~Shirahata, and T.~Komatsu, ``Universal score-based
  speech enhancement with high content preservation,'' in \emph{Proc.
  Interspeech}, 2024, pp. 1165--1169.

\bibitem{li2024masksr}
X.~Li, Q.~Wang, and X.~Liu, ``{MaskSR}: Masked language model for full-band
  speech restoration,'' in \emph{Proc. Interspeech}, 2024, pp. 2275--2279.

\bibitem{reuse}
S.-W. Fu, R.~Chao, X.~Yang, S.-F. Huang, R.~E. Zezario, R.~Nasretdinov,
  A.~Juki{\'c}, Y.~Tsao, and Y.-C.~F. Wang, ``Rethinking training targets,
  architectures and data quality for universal speech enhancement,'' in
  \emph{Proc. NeurIPS}, 2026.

\bibitem{koizumi2023miipher}
Y.~Koizumi, H.~Zen, S.~Karita, Y.~Ding, K.~Yatabe, N.~Morioka, Y.~Zhang,
  W.~Han, A.~Bapna, and M.~Bacchiani, ``Miipher: A robust speech restoration
  model integrating self-supervised speech and text representations,'' in
  \emph{Proc. IEEE WASPAA}, 2023.

\bibitem{karita2025miipher2}
S.~Karita, Y.~Koizumi, H.~Zen, H.~Ishikawa, R.~Scheibler, and M.~Bacchiani,
  ``{Miipher-2}: A universal speech restoration model for million-hour scale
  data restoration,'' in \emph{Proc. IEEE Workshop on Applications of Signal
  Processing to Audio and Acoustics (WASPAA)}, 2025, pp. 1--5.

\bibitem{nakata2025sidon}
W.~Nakata, Y.~Saito, Y.~Ueda, and H.~Saruwatari, ``Sidon: Fast and robust
  open-source multilingual speech restoration for large-scale dataset
  cleansing,'' in \emph{Proc. IEEE ICASSP}, 2026, pp. 17\,617--17\,621.

\bibitem{nakata2026dialoguesidon}
W.~Nakata, Y.~Saito, K.~Yamauchi, E.~Tsunoo, and H.~Saruwatari,
  ``{DialogueSidon}: Recovering full-duplex dialogue tracks from in-the-wild
  dialogue audio,'' in \emph{Proc. SIGDIAL}, 2026, pp. 1--12.

\bibitem{asai2026geneses}
K.~Asai, W.~Nakata, Y.~Saito, and H.~Saruwatari, ``Geneses: Unified generative
  speech enhancement and separation,'' in \emph{Proc. IEEE ICASSP}, 2026, pp.
  22\,207--22\,211.

\bibitem{duplexchat}
W.~Nakata, Y.~Saito, and H.~Saruwatari, ``{DuplexChat}: Constructing
  speaker-separated full-duplex dialogue speech at scale for spoken dialogue
  language modeling,'' in \emph{Proc. IEEE SLT}, 2026.

\bibitem{hu2023unifying}
Y.~Hu, C.~Chen, H.~Zou, X.~Zhong, and E.~S. Chng, ``Unifying speech enhancement
  and separation with gradient modulation for end-to-end noise-robust speech
  separation,'' in \emph{Proc. IEEE International Conference on Acoustics,
  Speech and Signal Processing (ICASSP)}, 2023, pp. 1--5.

\bibitem{wang2024geco}
H.~Wang, J.~Villalba, L.~Moro-Velazquez, J.~Hai, T.~Thebaud, and N.~Dehak,
  ``Noise-robust speech separation with fast generative correction,'' in
  \emph{Proc. Interspeech}, 2024, pp. 2165--2169.

\bibitem{saijo2023muse}
K.~Saijo, W.~Zhang, Z.-Q. Wang, S.~Watanabe, T.~Kobayashi, and T.~Ogawa, ``A
  single speech enhancement model unifying dereverberation, denoising, speaker
  counting, separation, and extraction,'' in \emph{Proc. IEEE Automatic Speech
  Recognition and Understanding Workshop (ASRU)}, 2023, pp. 1--6.

\bibitem{zmolikova2023tse}
K.~{\v{Z}}mol{\'i}kov{\'a}, M.~Delcroix, T.~Ochiai, K.~Kinoshita,
  J.~{\v{C}}ernock{\'y}, and D.~Yu, ``Neural target speech extraction: An
  overview,'' \emph{IEEE Signal Processing Magazine}, vol.~40, no.~3, pp.
  8--29, 2023.

\bibitem{xu2020spex}
C.~Xu, W.~Rao, E.~S. Chng, and H.~Li, ``{SpEx}: Multi-scale time domain speaker
  extraction network,'' \emph{IEEE/ACM Transactions on Audio, Speech, and
  Language Processing}, vol.~28, pp. 1370--1384, 2020.

\bibitem{afouras2018conversation}
T.~Afouras, J.~S. Chung, and A.~Zisserman, ``The conversation: Deep
  audio-visual speech enhancement,'' in \emph{Proc. Interspeech}, 2018, pp.
  3244--3248.

\bibitem{li2025realt}
S.~Li, S.~Wang, J.~Han, K.~Zhang, W.~Wang, and H.~Li, ``{REAL-T}: Real
  conversational mixtures for target speaker extraction,'' in \emph{Proc.
  Interspeech}, 2025.

\bibitem{wang2026realtse}
S.~Wang, Z.~Qian, K.~Zhang, J.~Han, Z.~Liu, X.~Yu, H.~Li, M.~Delcroix, K.~Yu,
  L.~Xie, M.~Li, and H.~Li, ``{SLT} 2026 {REAL-TSE} challenge: Real-world
  target speaker extraction from conversational recordings,'' in \emph{Proc.
  IEEE SLT}, 2026, \url{https://github.com/REAL-TSE/REAL-TSE-Challenge}.

\bibitem{delcroix2021sad}
M.~Delcroix, K.~{\v{Z}}mol{\'i}kov{\'a}, T.~Ochiai, K.~Kinoshita, and
  T.~Nakatani, ``Speaker activity driven neural speech extraction,'' in
  \emph{Proc. IEEE ICASSP}, 2021, pp. 6099--6103.

\bibitem{boeddeker2024tssep}
C.~Boeddeker, A.~S. Subramanian, G.~Wichern, R.~Haeb-Umbach, and J.~L. Roux,
  ``{TS-SEP}: Joint diarization and separation conditioned on estimated speaker
  embeddings,'' \emph{IEEE/ACM Transactions on Audio, Speech, and Language
  Processing}, vol.~32, pp. 1185--1197, 2024.

\bibitem{wang2025ssa}
W.~Wang, T.~Park, I.~Medennikov, J.~Wang, K.~Dhawan, H.~Huang, N.~{Rao
  Koluguri}, J.~Balam, and B.~Ginsburg, ``Speaker targeting via self-speaker
  adaptation for multi-talker {ASR},'' in \emph{Proc. Interspeech}, 2025, pp.
  5498--5502.

\bibitem{medennikov2026nemotron}
I.~Medennikov, T.~Park, T.~Timofeeva, H.~Huang, A.~Polok, S.~Kostandian,
  W.~Wang, D.~Gao, J.~Balam, and B.~Ginsburg, ``Nemotron 3 diarization:
  Advancing the accuracy-efficiency frontier in streaming speaker
  diarization,'' \emph{arXiv preprint arXiv:2611.12246}, 2026.

\bibitem{barrault2023seamlessm4t}
{Seamless Communication}, L.~Barrault, Y.-A. Chung, M.~C. Meglioli, D.~Dale,
  N.~Dong, P.-A. Duquenne, H.~Elsahar, H.~Gong, K.~Heffernan, J.~Hoffman
  \emph{et~al.}, ``Joint speech and text machine translation for up to 100
  languages,'' \emph{Nature}, vol. 637, no. 8046, pp. 587--593, 2025.

\bibitem{park2025sortformer}
T.~Park, I.~Medennikov, K.~Dhawan, W.~Wang, H.~Huang, N.~R. Koluguri, K.~C.
  Puvvada, J.~Balam, and B.~Ginsburg, ``Sortformer: A novel approach for
  permutation-resolved speaker supervision in speech-to-text systems,'' in
  \emph{Proc. ICML}, 2025.

\bibitem{cieri2004fisher}
C.~Cieri, D.~Miller, and K.~Walker, ``The {Fisher} corpus: A resource for the
  next generations of speech-to-text,'' in \emph{Proc. LREC}, 2004, pp. 69--71.

\bibitem{basis2026conversations}
{Basis}, ``Basis conversations 1500,'' Hugging Face Dataset,
  \url{https://huggingface.co/datasets/basis-ai/basis-conversations-1500},
  2026.

\bibitem{openyap2026}
{The Agentic Data Company}, ``Open yap {1K},'' Hugging Face Dataset,
  \url{https://huggingface.co/datasets/TheAgenticDataCompany/open-yap-1k},
  2026.

\bibitem{callhome2008eng}
{Linguistic Data Consortium}, ``{CABank} {English} {CallHome} corpus,''
  TalkBank, doi:10.21415/T5KP54, 2008.

\bibitem{callhome2008deu}
------, ``{CABank} {German} {CallHome} corpus,'' TalkBank, doi:10.21415/T56P4B,
  2008.

\bibitem{callhome2008jpn}
------, ``{CABank} {Japanese} {CallHome} corpus,'' TalkBank,
  doi:10.21415/T5H59V, 2008.

\bibitem{callhome2008spa}
------, ``{CABank} {Spanish} {CallHome} corpus,'' TalkBank,
  doi:10.21415/T51K54, 2008.

\bibitem{callhome2008zho}
------, ``{CABank} {Chinese} {CallHome} corpus,'' TalkBank,
  doi:10.21415/T54022, 2008.

\bibitem{ma2024fleursr}
M.~Ma, Y.~Koizumi, S.~Karita, H.~Zen, J.~Riesa, H.~Ishikawa, and M.~Bacchiani,
  ``{FLEURS-R}: A restored multilingual speech corpus for generation tasks,''
  in \emph{Proc. Interspeech}, 2024.

\bibitem{richter2024ears}
J.~Richter, Y.-C. Wu, S.~Krenn, S.~Welker, B.~Lay, S.~Watanabe, A.~Richard, and
  T.~Gerkmann, ``{EARS}: An anechoic fullband speech dataset benchmarked for
  speech enhancement and dereverberation,'' in \emph{Proc. Interspeech}, 2024,
  pp. 4873--4877.

\bibitem{meyer2022bibletts}
J.~Meyer, D.~Adelani, E.~Casanova, A.~{\"O}ktem, D.~Whitenack, J.~Weber, S.~K.
  Kabenamualu, E.~Salesky, I.~Orife, C.~Leong, P.~Ogayo, C.~C. Emezue,
  J.~Mukiibi, S.~Osei, A.~Agbolo, V.~Akinode, B.~Opoku, O.~Samuel, J.~Alabi,
  and S.~H. Muhammad, ``{BibleTTS}: A large, high-fidelity, multilingual, and
  uniquely {African} speech corpus,'' in \emph{Proc. Interspeech}, 2022, pp.
  2383--2387.

\bibitem{yamagishi2019vctk}
J.~Yamagishi, C.~Veaux, and K.~MacDonald, ``{CSTR VCTK} corpus: {English}
  multi-speaker corpus for {CSTR} voice cloning toolkit (version 0.92),''
  University of Edinburgh, The Centre for Speech Technology Research,
  doi:10.7488/ds/2645, 2019.

\bibitem{nguyen2023expresso}
T.~A. Nguyen, W.-N. Hsu, A.~D'Avirro, B.~Shi, I.~Gat, M.~Fazel-Zarani,
  T.~Remez, J.~Copet, G.~Synnaeve, M.~Hassid, F.~Kreuk, Y.~Adi, and E.~Dupoux,
  ``{Expresso}: A benchmark and analysis of discrete expressive speech
  resynthesis,'' in \emph{Proc. Interspeech}, 2023, pp. 4823--4827.

\bibitem{okamoto2023hificaptain}
T.~Okamoto, Y.~Shiga, and H.~Kawai, ``{Hi-Fi-CAPTAIN}: High-fidelity and
  high-capacity conversational speech synthesis corpus developed by {NICT},''
  \url{https://ast-astrec.nict.go.jp/en/release/hi-fi-captain/}, 2023.

\bibitem{takamichi2020jsutjvs}
S.~Takamichi, R.~Sonobe, K.~Mitsui, Y.~Saito, T.~Koriyama, N.~Tanji, and
  H.~Saruwatari, ``{JSUT} and {JVS}: Free {Japanese} voice corpora for
  accelerating speech synthesis research,'' \emph{Acoustical Science and
  Technology}, vol.~41, no.~5, pp. 761--768, 2020.

\bibitem{zeghidour2021wavesplit}
N.~Zeghidour and D.~Grangier, ``Wavesplit: End-to-end speech separation by
  speaker clustering,'' \emph{IEEE/ACM Transactions on Audio, Speech, and
  Language Processing}, vol.~29, pp. 2840--2849, 2021.

\bibitem{wang2025metacat}
J.~Wang, W.~Wang, K.~Dhawan, T.~Park, M.~Kim, I.~Medennikov, H.~Huang, N.~R.
  Koluguri, J.~Balam, and B.~Ginsburg, ``{META-CAT}: Speaker-informed speech
  embeddings via meta information concatenation for multi-talker {ASR},'' in
  \emph{Proc. IEEE ICASSP}, 2025, pp. 1--5.

\bibitem{kuhn1955hungarian}
H.~W. Kuhn, ``The {Hungarian} method for the assignment problem,'' \emph{Naval
  Research Logistics Quarterly}, vol.~2, no. 1--2, pp. 83--97, 1955.

\bibitem{saijo2025urgent}
K.~Saijo, W.~Zhang, S.~Cornell, R.~Scheibler, C.~Li, Z.~Ni, A.~Kumar, M.~Sach,
  Y.~Fu, W.~Wang, T.~Fingscheidt, and S.~Watanabe, ``Interspeech 2025 {URGENT}
  speech enhancement challenge,'' in \emph{Proc. Interspeech}, 2025, pp.
  858--862.

\bibitem{adamw}
I.~Loshchilov and F.~Hutter, ``Decoupled weight decay regularization,'' in
  \emph{Proc. ICLR}, 2019.

\bibitem{zen2019libritts}
H.~Zen, V.~Dang, R.~Clark, Y.~Zhang, R.~J. Weiss, Y.~Jia, Z.~Chen, and Y.~Wu,
  ``{LibriTTS}: A corpus derived from {LibriSpeech} for text-to-speech,'' in
  \emph{Proc. Interspeech}, 2019, pp. 1526--1530.

\bibitem{conneau2023fleurs}
A.~Conneau, M.~Ma, S.~Khanuja, Y.~Zhang, V.~Axelrod, S.~Dalmia, J.~Riesa,
  C.~Rivera, and A.~Bapna, ``{FLEURS}: Few-shot learning evaluation of
  universal representations of speech,'' in \emph{Proc. IEEE SLT}, 2023, pp.
  798--805.

\bibitem{godfrey1992switchboard}
J.~J. Godfrey, E.~C. Holliman, and J.~McDaniel, ``Switchboard: Telephone speech
  corpus for research and development,'' in \emph{Proc. IEEE ICASSP}, 1992, pp.
  517--520.

\bibitem{chen2022wavlm}
S.~Chen, C.~Wang, Z.~Chen, Y.~Wu, S.~Liu, Z.~Chen, J.~Li, N.~Kanda,
  T.~Yoshioka, X.~Xiao, J.~Wu, L.~Zhou, S.~Ren, Y.~Qian, Y.~Qian, J.~Wu,
  M.~Zeng, X.~Yu, and F.~Wei, ``{WavLM}: Large-scale self-supervised
  pre-training for full stack speech processing,'' \emph{IEEE Journal of
  Selected Topics in Signal Processing}, vol.~16, no.~6, pp. 1505--1518, 2022.

\bibitem{klement2026merl}
D.~Klement, Y.~Masuyama, C.~Boeddeker, K.~Saijo, J.~Richter, G.~Wichern, and
  J.~{Le Roux}, ``Technical report for {MERL}'s {Real-TSE} challenge
  submission,'' \url{https://real-tse.github.io/assets/pdf/MERL-SA-Track2.pdf},
  2026.

\bibitem{yijiahe2026}
{YiJiaHe}, ``System description,''
  \url{https://real-tse.github.io/assets/pdf/YiJiaHe-Track2.pdf}, 2026.

\bibitem{li2026cartse}
L.~Li and S.~Seki, ``{CARTSE} submission to the {REAL-TSE} challenge track 2:
  Offline target speaker extraction,''
  \url{https://real-tse.github.io/assets/pdf/CARTSE-Track2.pdf}, 2026.

\bibitem{pratap2024mms}
V.~Pratap, A.~Tjandra, B.~Shi, P.~Tomasello, A.~Babu, S.~Kundu, A.~Elkahky,
  Z.~Ni, A.~Vyas, M.~Fazel-Zarandi, A.~Baevski, Y.~Adi, X.~Zhang, W.-N. Hsu,
  A.~Conneau, and M.~Auli, ``Scaling speech technology to 1,000+ languages,''
  \emph{Journal of Machine Learning Research}, vol.~25, no.~97, pp. 1--52,
  2024.

\bibitem{yao2024zipformer}
Z.~Yao, L.~Guo, X.~Yang, W.~Kang, F.~Kuang, Y.~Yang, Z.~Jin, L.~Lin, and
  D.~Povey, ``Zipformer: A faster and better encoder for automatic speech
  recognition,'' in \emph{Proc. ICLR}, 2024.

\bibitem{wang2023wespeaker}
H.~Wang, C.~Liang, S.~Wang, Z.~Chen, B.~Zhang, X.~Xiang, Y.~Deng, and Y.~Qian,
  ``{WeSpeaker}: A research and production oriented speaker embedding learning
  toolkit,'' in \emph{Proc. IEEE ICASSP}, 2023, pp. 1--5.

\bibitem{reddy2021dnsmos}
C.~K.~A. Reddy, V.~Gopal, and R.~Cutler, ``{DNSMOS}: A non-intrusive perceptual
  objective speech quality metric to evaluate noise suppressors,'' in
  \emph{Proc. IEEE ICASSP}, 2021, pp. 6493--6497.

\bibitem{xu2026fireredasr2s}
K.~Xu, Y.~Jia, K.~Huang, J.~Chen, W.~Li, K.~Liu, F.-L. Xie, X.~Tang, and Y.~Hu,
  ``{FireRedASR2S}: A state-of-the-art industrial-grade all-in-one automatic
  speech recognition system,'' \emph{arXiv preprint arXiv:2603.10420}, 2026.

\end{thebibliography}

\end{document}